\documentclass[11pt,onecolumn,journal,letterpaper]{IEEEtran}
\usepackage[T1]{fontenc}
\usepackage{newtxtext,amsmath,newtxmath}
\usepackage[letterpaper,left=24mm,right=24mm,top=22mm,bottom=24mm,headheight=14pt,headsep=6mm]{geometry}
\usepackage{booktabs,array,microtype,cite}
\usepackage[hidelinks,pdftitle={New results on constructions of APN functions derived from the relative trace framework},pdfauthor={Lijing Zheng; Haibin Kan; Yanjun Li; Jie Peng; Deng Tang}]{hyperref}
\usepackage{orcidlink}
\ifdefined\pdfglyphtounicode\pdfglyphtounicode{ij}{0069 006A}\fi
\newtheorem{theorem}{Theorem}
\newtheorem{lemma}{Lemma}
\newtheorem{corollary}{Corollary}
\newtheorem{proposition}{Proposition}
\newtheorem{remark}{Remark}
\newtheorem{example}{Example}
\newcommand{\F}{\mathbb F}
\newcommand{\Tr}{\operatorname{Tr}}

\newcommand{\T}{\operatorname{Tr}_m^n}
\begin{document}
\title{New results on constructions of APN functions\\derived from the relative trace framework}
\author{Lijing~Zheng\textsuperscript{\orcidlink{0000-0002-0242-5200}},
Haibin~Kan\textsuperscript{\orcidlink{0000-0003-3062-5004}},~\IEEEmembership{Member,~IEEE},
Yanjun~Li\textsuperscript{\orcidlink{0000-0003-0999-5895}},
Jie~Peng\textsuperscript{\orcidlink{0000-0002-0704-3789}},
and~Deng~Tang\textsuperscript{\orcidlink{0000-0002-8373-9200}}%
\thanks{\emph{(Corresponding author: Haibin Kan.)}}%
\thanks{Lijing Zheng is with the School of Mathematics and Physics,
University of South China, Hengyang, Hunan 421001, China
\mbox{(e-mail: \href{mailto:zhenglijing817@163.com}{zhenglijing817@163.com})}.}%
\thanks{Haibin Kan is with the Shanghai Key Laboratory of Intelligent
Information Processing, School of Computer Sciences, and the Shanghai
Engineering Center of Blockchains, Fudan University, Shanghai 200433,
China \mbox{(e-mail: \href{mailto:hbkan@fudan.edu.cn}{hbkan@fudan.edu.cn})}.}%
\thanks{Yanjun Li is with the Institute of Statistics and Applied Mathematics,
Anhui University of Finance and Economics, Bengbu, Anhui 233030, China,
and also with the Mathematics and Science College, Shanghai Normal
University, Shanghai 200234, China
\mbox{(e-mail: \href{mailto:yanjlmath90@163.com}{yanjlmath90@163.com})}.}%
\thanks{Jie Peng is with the Mathematics and Science College,
Shanghai Normal University, Shanghai 200234, China\newline
\mbox{(e-mail: \href{mailto:jpeng@shnu.edu.cn}{jpeng@shnu.edu.cn})}.}%
\thanks{Deng Tang is with the School of Electronic Information and
Electrical Engineering, Shanghai Jiao Tong University, Shanghai 200240,
China \mbox{(e-mail: \href{mailto:dtang@foxmail.com}{dtang@foxmail.com})}.}}
\markboth{New results on constructions of APN functions derived from the relative trace framework}{New results on constructions of APN functions derived from the relative trace framework}
\maketitle
\begin{abstract}
	Let $q=2^m$. Using the relative trace framework introduced
	in our previous work, we construct two new infinite families
	of quadratic almost perfect nonlinear (APN) functions over
	$\F_{q^2}$. The first family exists for both odd and even
	$m$, and the second for even $m$. In both constructions,
	we take $H(z)=\rho z^{q+1}$, where $\rho+\rho^q=1$,
	and establish necessary and sufficient conditions on the
	parameter $u$ for the resulting functions to be APN.
	In particular, for odd $m\ge5$, we obtain an infinite
	family of quadratic APN functions none of which is
	CCZ-equivalent to a cyclotomic mapping or to a multivariate
	projective mapping over any $\F_{2^k}$ with $k>1$.
	For even $m$, both families are $m$-projective over $\F_4$.
	Moreover, for even $m\ge6$, no APN function in either
	family is CCZ-equivalent to a cyclotomic mapping or to a
	multivariate projective mapping over $\F_{2^k}$ with $k>2$.
	By comparing the spectra of the corresponding
	ortho-derivatives, we obtain three pairwise CCZ-inequivalent
	examples in dimension ten and two in dimension twelve.
	Two of the former are CCZ-inequivalent to all 29 previously
	known quadratic APN functions considered in this paper.
	All five examples are CCZ-inequivalent to the APN functions
	obtained from the known infinite families considered herein.
\end{abstract}

\begingroup
\small
\noindent
\begin{tabular}{@{}>{\bfseries}l@{\quad}l@{}}
\IEEEkeywordsname & APN functions, CCZ-equivalence, 
ortho-derivative, quadratic functions, relative trace.\\[0.5ex]
MSC 2020 & Primary 11T71 \qquad Secondary 11T06, 94A60
\end{tabular}\par
\endgroup

\section{Introduction}

\IEEEPARstart{L}{et} $\F_{2^n}$ be the finite field with $2^n$
elements. A function $f$ over $\F_{2^n}$ is called almost perfect
nonlinear (APN) if for any $a\in\F_{2^n}^*$ and $b\in\F_{2^n}$,
the equation $f(x+a)+f(x)=b$ has at most two solutions.
Since the solutions occur in pairs, this is the smallest possible
differential uniformity in characteristic two~\cite{Nyberg}.
Finding APN functions which are inequivalent to the known ones
is a basic problem in the study of vectorial Boolean functions.

Carlet, Charpin and Zinoviev introduced an equivalence relation
which preserves the APN property~\cite{CCZ}. It is now called
CCZ-equivalence. For quadratic APN functions, Yoshiara~\cite{Yoshiara}
proved that CCZ-equivalence coincides with extended affine
(EA) equivalence. For small dimensions, the differential spectrum
and the extended Walsh spectrum of the ortho-derivative provide
efficient methods for proving CCZ-inequivalence~\cite{CCP}.

Let $n=2m$ and $q=2^m$. In our previous work~\cite{Zheng},
we observed that two infinite families of APN quadrinomials
of Budaghyan, Helleseth and Kaleyski~\cite{BHK} can be written as
\begin{equation}\label{eq:zheng}
	f(z)=a\Tr_m^n(H(z))+a^q\Tr_m^n(G(z)),
	\qquad a\in\F_{q^2}\setminus\F_q,
\end{equation}
where $H$ and $G$ are quadratic monomials. This led us to
consider arbitrary quadratic functions $H$ and $G$ satisfying
$H(0)=G(0)=0$. We obtained infinite families by choosing
suitable monomials and also considered quadratic binomials
in \cite[Remark~3]{Zheng}.

For recent results on the construction of quadratic APN
functions in even dimensions, we refer the reader
to~\cite{Gologlu,LZLQ,CLV,HIK,IK,SQL,Cal}.
Baudrin, Canteaut and Perrin~\cite[Th.~1]{BCP}
recently revealed a common structural property shared by most of
the known infinite families of quadratic APN functions.
More precisely, excluding the monomial families, their
result covers 18 of the 21 infinite families known at
the time. In even dimensions, the representatives of
these families are linearly equivalent to cyclotomic
mappings or to $2$-, $3$- or $4$-projective mappings.
In particular, the APN functions obtained in
\cite[Th.~2]{Zheng} by taking $H$ and $G$ to be
monomials are linearly equivalent to
$2$-projective mappings over $\F_q$
\cite[p.~14]{BCP}.

Interestingly, most of the known CCZ-equivalence classes of
quadratic APN functions in dimension eight contain neither a
cyclotomic mapping nor a multivariate projective
mapping~\cite[Th.~6]{BCP}. In view of this observation,
Baudrin, Canteaut and Perrin~\cite[p.~12]{BCP} pointed out that
it would be of major interest to find an infinite family of APN
functions none of which is CCZ-equivalent to a multivariate
projective mapping.

Motivated by our previous work~\cite[Remark~3]{Zheng},
we continued our search for quadratic APN functions of
the form~\eqref{eq:zheng} over $\F_{2^{10}}$ by varying
the number of terms, the exponents and the coefficients
of $H$ and $G$. Our experiments led to
\[
H(z)=\rho z^{33},\qquad
G(z)=z^3+z^{34}+z^{68}+uz^{12},
\]
where $\rho+\rho^{32}=1$. By testing all
$u\in\F_{2^{10}}$, we found that $f$ is APN if and
only if $u^{33}=1$ and $u^{11}\ne 1$.
Note that $33=q+1$, $34=q+2$ and $68=2q+4$ for
$q=2^5$, and that the above conditions on $u$ are
equivalent to $u$ being a noncube in $U_{q+1}$, where $U_{q+1}$ denotes the multiplicative group
of $(q+1)$st roots of unity in $\F_{q^2}$.
These observations led us to generalize this construction
to all odd $m\geq 3$. For even $m$, by retaining
$H(z)=\rho z^{q+1}$ with $\rho+\rho^q=1$ and modifying
$G(z)$, we extend the first family and obtain a second
one, both involving noncubes in $\F_q^*$.

Of particular interest is the first family when $m\ge 5$ is odd.
We show that no APN function in this family is CCZ-equivalent
to a cyclotomic mapping or to a multivariate projective mapping
over any $\F_{2^k}$ with $k>1$. This gives an infinite family
of the type sought by Baudrin, Canteaut and
Perrin~\cite[p.~12]{BCP}. Moreover, if $u$ has multiplicative
order $q+1$, then the full automorphism group of the graph of
the corresponding function has order $2^{2m}$, the smallest
possible for a quadratic function over $\F_{q^2}$.
For even $m$, both families are $m$-projective over $\F_4$.
The field is fixed while the number of coordinates is unbounded,
as suggested in \cite[p.~28]{BCP}. For $m\ge5$, our APN functions
are CCZ-inequivalent to those in \cite[Table~1]{BCP} in the
same dimension.

Section~\ref{sec:pre} gives the preliminaries.
In Section~\ref{sec:construction} we present the two families,
prove the APN property and study CCZ-equivalence to cyclotomic
and projective mappings. In Section~\ref{sec:ten} we compare
examples in dimensions ten and twelve with previously known
functions by means of the differential and extended Walsh
spectra of their ortho-derivatives.

\section{Preliminaries}\label{sec:pre}

For positive integers $m,n$ with $m\mid n$, the trace function
from $\F_{2^n}$ to $\F_{2^m}$ is defined by
\[
             \Tr_m^n(x)=\sum_{i=0}^{n/m-1}x^{2^{mi}}.
\]

Every function $f$ over $\F_{2^n}$ can be written uniquely as
$f(x)=\sum_{i=0}^{2^n-1}a_i x^i$ with $a_i\in\F_{2^n}$.
The \emph{binary weight} of $i$ is the number of ones in its
binary expansion. For $f\ne0$, the \emph{algebraic degree} of
$f$ is the largest binary weight of an exponent $i$ with $a_i\ne0$.
We assign degree zero to the zero function.
Functions of algebraic degree at most one are called \emph{affine},
and those of algebraic degree two are called \emph{quadratic}.

For a quadratic function $f$ over $\F_{2^n}$, put
\[
     \Delta_{d,f}(t)=f(dt+d)+f(dt)+f(d)+f(0).
\]
The function $f$ is APN if and only if $\Delta_{d,f}(t)=0$
has only the solutions $0,1$ for every $d\ne0$.
We shall use the following criterion from \cite[Lemma~1]{Zheng}.
\begin{lemma}\label{lem:zheng}
Let $n=2m$, $q=2^m$ and  $f$ be given by \eqref{eq:zheng}, with $H,G$ quadratic.
Then $f$ is APN if and only if for every $d\in\F_{q^2}^*$,
the system
\begin{equation}\label{eq:zhcriterion}
       \Delta_{d,H}(t)\in\F_q,\qquad
       \Delta_{d,G}(t)\in\F_q
\end{equation}
has only the solutions $t=0,1$.
\end{lemma}

Two functions $f,g$ are EA-equivalent if $g=A_1\circ f\circ A_2+A_3$
for affine permutations $A_1,A_2$ and an affine function $A_3$.
They are CCZ-equivalent \cite{CCZ} if an affine permutation of the product
space maps the graph of $f$ onto the graph of $g$.

For a quadratic $f$ the mapping
\[
       B_f(d,z)=f(d+z)+f(d)+f(z)+f(0)
\]
is bilinear and is called the polar of $f$. If $f$ is APN,
$B_f(d,\cdot)$ has rank $n-1$ for all $d\ne0$. The
\emph{ortho-derivative}  $\Pi_f$ \cite{CCP} is defined by $\Pi_f(0)=0$
and, for $d\ne0$, by the unique $\Pi_f(d)\ne0$ satisfying
\begin{equation}\label{eq:pi}
       \Tr_1^n\big(\Pi_f(d)B_f(d,x)\big)=0
            \quad\text{for all }x\in\F_{2^n}.
\end{equation}

For a function $F$ over $\F_{2^n}$, let
\begin{align*}
 \delta_F(a,b)&=\#\{x\in\F_{2^n}:F(x+a)+F(x)=b\},\\
 W_F(b,a)&=\sum_{x\in\F_{2^n}}(-1)^{\Tr_1^n(bx+aF(x))}.
\end{align*}
The differential spectrum of $F$ is the multiset of
$\delta_F(a,b)$ for $a\ne0$ and all $b$. Its extended Walsh
spectrum is the multiset of $|W_F(b,a)|$ for all $b$ and
$a\ne0$. If two quadratic APN functions are CCZ-equivalent,
their ortho-derivatives are linearly equivalent
\cite{Yoshiara,CCP}. Therefore, a difference in either of the
two spectra of the ortho-derivatives proves CCZ-inequivalence.
However, equality of both spectra does not
necessarily imply CCZ-equivalence.

\section{Two Infinite Families of APN Functions}\label{sec:construction}

Unless otherwise stated, let $n=2m$, $q=2^m$ and
$\Tr_m^n(x)=x+x^q$. Denote by $U_{q+1}$ the multiplicative group of
$(q+1)$st roots of unity in $\F_{q^2}$, i.e.,
\[
U_{q+1}=\{x\in\F_{q^2}^*:x^{q+1}=1\}.
\]

\begin{theorem}\label{th:construction}
	Let $m\geq 2$ be an integer, $n=2m$ and $q=2^m$.
	Let $a\in\F_{q^2}\setminus\F_q$ and
	$\rho\in\F_{q^2}$ with $\Tr_m^n(\rho)=1$.
	Consider the function $f$ over $\F_{q^2}$ defined by
	\begin{equation}\label{eq:traceform}
		f(z)=a\Tr_m^n(H(z))+a^q\Tr_m^n(G(z)),
		\qquad H(z)=\rho z^{q+1}.
	\end{equation}
	According to the choice of $G(z)$, we obtain
	the following two families of quadratic APN functions.
	
	\smallskip
	\noindent\textit{i) The first family.}
	Let $\ell\in\F_q^*$ and denote by $f_{\ell,u}$
	the function given by \eqref{eq:traceform} with
	$G(z)$ specified as follows.
	
	If $m$ is odd, let $u\in U_{q+1}$ and take
	\begin{equation}\label{eq:oddall}
		G(z)=\ell(z^3+z^{q+2})+z^{2q+4}
		+\ell^{-2}uz^{12}.
	\end{equation}
	Then $f_{\ell,u}$ is APN if and only if
	$u^{(q+1)/3}\ne1$.
	
	If $m$ is even, let $u\in\F_q^*$ and take
	\begin{equation}\label{eq:evenI}
		\begin{aligned}
			G(z)={}&\ell\big(\rho^3z^3+\rho^{q+2}z^{q+2}\big)
			+\rho^{2q+2}z^6+(\rho^{q+1}+1)^2z^{2q+4}\\
			&+\ell^{-2}\big((u\rho^{12q}+u^{-1})z^{12}
			+(u\rho^{8q+4}+u^{-1})z^{4q+8}\big).
		\end{aligned}
	\end{equation}
	Then $f_{\ell,u}$ is APN if and only if
	$u^{(q-1)/3}\ne1$.
	
	\smallskip
	\noindent\textit{ii) The second family.}
	Let $m$ be even and $u\in\F_q^*$.
	Denote by $g_u$ the function given by
	\eqref{eq:traceform} with
	\begin{equation}\label{eq:evenII}
		\begin{aligned}
			G(z)={}&\rho^{3q}z^3+\rho^{2q+1}z^{q+2}
			+\rho^{4q}(z^6+z^{2q+4})\\
			&+(u\rho^{12q}+u^{-1})z^{12}
			+(u\rho^{8q+4}+u^{-1})z^{4q+8}.
		\end{aligned}
	\end{equation}
	Then $g_u$ is APN if and only if
	$u^{(q-1)/3}\ne1$.
\end{theorem}
\begin{IEEEproof}
We have $\T(H(z))=z^{q+1}$. 
To evaluate $\T(G(z))$, we use the notation
in Table~\ref{tab:models}.
We first show that the conditions on $u$ in the
theorem can be expressed in a unified form.
Indeed, if $m$ is odd, then $u^{q+1}=1$ and
$q-1\equiv1\pmod 3$. Hence
\[
u^{(q^2-1)/3}
=\left(u^{(q+1)/3}\right)^{q-1}
=u^{(q+1)/3}.
\]
If $m$ is even, then $u^{q-1}=1$ and
$q+1\equiv-1\pmod 3$. Hence
\[
u^{(q^2-1)/3}
=\left(u^{(q-1)/3}\right)^{q+1}
=u^{-(q-1)/3}.
\]
Thus, in all three cases, the condition on $u$
in the theorem is equivalent to
\[
u^{(q^2-1)/3}\ne1,
\]
that is, $u$ is a noncube in $\F_{q^2}^*$.

\begin{table}[!htb]
	\centering
	\caption{Relative Traces Used in the Proof of
		Theorem~\ref{th:construction}}
	\label{tab:models}
	\begin{tabular}{ccccc}
		\toprule
		Function & $m$ & Range of $u$ & $D(z)$ & $P(z)$\\
		\midrule
		$f_{\ell,u}$ & odd & $U_{q+1}$ &
		$\T(z)$ & $z^{q+1}$\\
		$f_{\ell,u}$ & even & $\F_q^*$ & $\T(\rho z)$ &
		$z^{q+1}+\T(\rho^q z^2)$\\
		$g_u$ & even & $\F_q^*$ & $\T(\rho^q z)$ &
		$z^{q+1}+\T(\rho^q z^2)$\\
		\bottomrule
	\end{tabular}
\end{table}

Let $h\in\F_{q^2}^*$ be the unique element satisfying
$h^4=u$. We have
\[
\begin{cases}
	h\in U_{q+1}, & \text{if $m$ is odd},\\
	h\in\F_q^*, & \text{if $m$ is even}.
\end{cases}
\]
 Put
\begin{equation}\label{eq:Ch}
 C_h(z)=
 \begin{cases}
 \T(hz^3),&m\ \text{odd},\\
 \T\big((h\rho^{3q}+h^{-1})z^3+(h\rho^{2q+1}+h^{-1})z^{q+2}\big),&m\ \text{even}.
 \end{cases}
\end{equation}
Then
\begin{equation}\label{eq:R}
 \T(G(z))=\ell D(z)^3+P(z)^2D(z)^2+\ell^{-2}C_h(z)^4,
\end{equation}
where $\ell$ denotes the parameter in part~$i$)
and is understood to be $1$ in part~$ii$).
Indeed, $\T(z)^3=\T(z^3+z^{q+2})$, $z^{q+1}\T(z)=\T(z^{q+2})$ for $z\in\F_{q^2}$.
For even $m$,  we obtain
\begin{align*}
 C_h(z)&=h\T(\rho^q z)^3+h^{-1}\T(z)^3,\\
 P(z)\T(\rho z)&=\T\big(\rho^{q+1}z^3+(\rho^{q+1}+1)z^{q+2}\big),\\
 P(z)\T(\rho^q z)&=\T\big(\rho^{2q}(z^3+z^{q+2})\big).
\end{align*}
These identities give \eqref{eq:R} on taking the trace in
\eqref{eq:oddall}--\eqref{eq:evenII}.

Let $d\in\F_{q^2}^*$. By Lemma~\ref{lem:zheng}, we first
consider the condition $\Delta_{d,H}(t)\in\F_q$.
Since
\[
\Delta_{d,H}(t)=\rho d^{q+1}(t^q+t)
\]
and $\T(\rho)=1$, we have
\[
\Delta_{d,H}(t)\in\F_q
\quad\text{if and only if}\quad
\T(\Delta_{d,H}(t))=d^{q+1}(t^q+t)=0.
\]
Hence $t\in\F_q$. Note that, for every $s\in\F_q$, we have
\[
D(sd)=sD(d),\qquad P(sd)=s^2P(d),\qquad
C_h(sd)=s^3C_h(d).
\]
Put $w=t^2+t$.
Since $(t+1)^3+t^3+1=w$, it follows from \eqref{eq:R}
that the condition $\Delta_{d,G}(t)\in\F_q$ in
Lemma~\ref{lem:zheng} is equivalent to
\begin{equation}\label{eq:L}
	\T(\Delta_{d,G}(t))
	=\ell D(d)^3w+P(d)^2D(d)^2w^2
	+\ell^{-2}C_h(d)^4w^4=0.
\end{equation}
In particular, for any $s\in\F_q^*$, replacing $d$ by $sd$
and $w$ by $w/s^3$ simultaneously leaves the polynomial
expression in \eqref{eq:L} unchanged.

By Lemma~\ref{lem:zheng}, it remains to determine
whether \eqref{eq:L} admits a solution
$t\in\F_q\setminus\F_2$ for some $d\in\F_{q^2}^*$,
where $w=t^2+t$.

\smallskip
\noindent\textbf{ Sufficiency.}
Assume that $u$ is a noncube in $\F_{q^2}^*$.
We shall show that $w=0$ is the only solution of
\eqref{eq:L} in $\F_q$ for every $d\in\F_{q^2}^*$.

We first consider the expression of $C_h(d)^4$.
For even $m$, since $\rho+\rho^q=1$, we have
\begin{equation}\label{eq:P}
	\begin{aligned}
		P(d)=d^{q+1}+\T(\rho^qd^2)=(d+d^q)(\rho^qd+\rho d^q)=\T(d)\T(\rho^qd).
	\end{aligned}
\end{equation}
It follows from \eqref{eq:Ch} and $h^4=u$ that
\[
C_h(d)^4=
\begin{cases}
	ud^{12}+u^{-1}d^{12q},
	& \text{if $m$ is odd},\\[1mm]
	u\T(\rho^qd)^{12}+u^{-1}\T(d)^{12},
	& \text{if $m$ is even}.
\end{cases}
\]
In both cases, the product of the two summands of $C_h(d)^4$
on the right-hand side is $P(d)^{12}$. Indeed, by Table~\ref{tab:models}, for odd $m$, we have
\[
ud^{12}\cdot u^{-1}d^{12q}
=(d^{q+1})^{12}=P(d)^{12}.
\]
For even $m$, it follows from \eqref{eq:P} that
\[
\begin{aligned}
	&u\T(\rho^qd)^{12}\cdot u^{-1}\T(d)^{12}=\big(\T(\rho^qd)\T(d)\big)^{12}
	=P(d)^{12}.
\end{aligned}
\]
Moreover, the two summands cannot vanish simultaneously.
Indeed, for even $m$, if $\T(d)=0$, then $d\in\F_q^*$
and hence
\[
\T(\rho^qd)=d\T(\rho^q)=d\ne0.
\]
Since $u$ is a noncube in $\F_{q^2}^*$, each nonzero
summand in the above expression of $C_h(d)^4$
is a noncube in $\F_{q^2}^*$.

Suppose, to the contrary, that \eqref{eq:L} holds
for some $w\in\F_q^*$.
Multiplying \eqref{eq:L} by $\ell^2/w^4$, we obtain
\[
\left(\frac{\ell D(d)}{w}\right)^3
+P(d)^2\left(\frac{\ell D(d)}{w}\right)^2
=C_h(d)^4.
\]
Put $Z=\ell D(d)/w$. Then $Z\in\F_q$ and
\begin{equation}\label{eq:cubic}
	Z^3+P(d)^2Z^2=C_h(d)^4.
\end{equation}
To derive a contradiction, we shall show that
each nonzero summand in the above expression of
$C_h(d)^4$ is a cube in $\F_{q^2}^*$. Note that  we have
\[
\begin{aligned}
	Z^3+P(d)^2Z^2
	&=(Z+P(d)^2)^3+P(d)^4(Z+P(d)^2).
\end{aligned}
\]
We consider the  equation
\[
X^2+(Z+P(d)^2)X+P(d)^4=0.
\]
Let $v_1$ and $v_2$ be its two roots,
counted with multiplicity.
Since the coefficients of the above equation belong
to $\F_q$, both roots lie in $\F_{q^2}$.
By Vieta's formulas, we have
\[
v_1+v_2=Z+P(d)^2,\qquad v_1v_2=P(d)^4.
\]
It follows from \eqref{eq:cubic} that
\[
\begin{aligned}
	v_1^3+v_2^3
	&=(v_1+v_2)^3+v_1v_2(v_1+v_2)=(Z+P(d)^2)^3+P(d)^4(Z+P(d)^2)=Z^3+P(d)^2Z^2=C_h(d)^4.
\end{aligned}
\]
Furthermore,
\[
v_1^3v_2^3=P(d)^{12}.
\]
Thus, $v_1^3$ and $v_2^3$ have the same sum and
product as the two summands in the above expression
of $C_h(d)^4$. They thus coincide with
these two summands up to order.
This contradicts the fact that at least one of
the two summands is nonzero and that each nonzero
summand is a noncube in $\F_{q^2}^*$.

Hence $w=0$, which implies that $t=0$ or $1$.
By Lemma~\ref{lem:zheng}, $f$ is APN.

\smallskip
\noindent\textbf{Necessity.}
Conversely, suppose that $u$ is a cube in
$\F_{q^2}^*$.
By Lemma~\ref{lem:zheng}, it suffices to find
$d\in\F_{q^2}^*$ and $t\in\F_q\setminus\F_2$
such that \eqref{eq:L} holds with $w=t^2+t$.
We distinguish the following two cases.

\smallskip
\noindent\textit{Case 1: $m$ is odd.}

In this case, we have $u^{(q+1)/3}=1$.
Since $\gcd(6,q+1)=3$, the equation
\[
v^6=u^{-1}
\]
has exactly three solutions in $U_{q+1}$.
Choose one of them such that $v\ne1$. Let $d=1+v$. Since $v^q=v^{-1}$, we have
\[
\frac{d}{d^q}
=\frac{1+v}{1+v^{-1}}=v.
\]
Since $v\ne1$, we have $d\notin\F_q$ and hence
\[
D(d)=\T(d)\ne0,\qquad P(d)=d^{q+1}\ne0.
\]
Moreover, it follows from $v^6=u^{-1}$ that
\[
\begin{aligned}
	C_h(d)^4=ud^{12}+u^{-1}d^{12q}=d^{12q}\left(u\left(\frac{d}{d^q}\right)^{12}
	+u^{-1}\right)=d^{12q}(uv^{12}+u^{-1})=0.
\end{aligned}
\]
Thus, \eqref{eq:cubic} reduces to
\[
Z^3+P(d)^2Z^2=0.
\]
Taking $Z=P(d)^2$, we obtain
\[
w=\frac{\ell D(d)}{P(d)^2}\in\F_q^*.
\]
Hence \eqref{eq:L} holds for the above $d$ and $w$.

It remains to find a nonzero solution of
\eqref{eq:L} of the form $t^2+t$.
To this end, take any $t\in\F_q\setminus\F_2$.
Since $m$ is odd, we have $\gcd(3,q-1)=1$.
Thus, there exists $b\in\F_q^*$ such that
\[
b^3=\frac{t^2+t}{w}.
\]
Recall that replacing $d$ by $d/b$ and $w$ by
$wb^3$ simultaneously leaves \eqref{eq:L} unchanged.
Therefore, \eqref{eq:L} holds for $d/b$ and
$wb^3=t^2+t$, as desired.

\smallskip
\noindent\textit{Case 2: $m$ is even.}

In this case, we have $u^{(q-1)/3}=1$, which implies
that $u$ is a cube in $\F_q^*$.
Let $d=1$. Since $\T(1)=0$ and
$\T(\rho)=\T(\rho^q)=1$, it follows from
Table~\ref{tab:models} and \eqref{eq:Ch} that
\[
D(1)=1,\qquad P(1)=0,\qquad C_h(1)=h.
\]
Then \eqref{eq:L} becomes
\[
\ell w+\ell^{-2}uw^4=0.
\]
For $w\ne0$, the above equation is equivalent to
\[
w^3=\frac{\ell^3}{u}.
\]
Since $u$ is a cube in $\F_q^*$ and $3\mid(q-1)$,
the above equation has exactly three distinct roots
$w_1,w_2,w_3$ in $\F_q^*$.
By Vieta's formulas, we have
\[
w_1+w_2+w_3=0.
\]
Taking the absolute trace on both sides yields
\[
\Tr_1^m(w_1)+\Tr_1^m(w_2)+\Tr_1^m(w_3)=0,
\]
which implies that
at least one of these three roots has absolute
trace zero. Without loss of generality, assume that
$\Tr_1^m(w_1)=0$. It follows that the equation
\[
t^2+t=w_1
\]
has two solutions in $\F_q$.
Since $w_1\ne0$, neither of them belongs to $\F_2$.
Thus, \eqref{eq:L} holds for $d=1$ and
$w_1=t^2+t$ with $t\in\F_q\setminus\F_2$.

Combining the above two cases, we conclude from
Lemma~\ref{lem:zheng} that $f$ is not APN.
This completes the proof.
\end{IEEEproof}

We next consider the homogeneity of the functions in
Theorem~\ref{th:construction}. We first recall two definitions
from \cite[Defs.~3 and~6]{BCP}, in which $n$ is an arbitrary
positive integer. A function $F$ over $\F_{2^n}$ with $F(0)=0$ is called
\emph{cyclotomic} with respect to a nontrivial subgroup
$S$ of $\F_{2^n}^*$ if
 $F(\lambda z)=\lambda^dF(z)$ for some $d$ and
all $\lambda\in S$, $z\in\F_{2^n}$. For $k\mid n$, $k>1$, $F$ is
\emph{$(n/k)$-projective} over $\F_{2^k}$ if its coordinates over this field
satisfy $F_i(\lambda z)=\lambda^{d_i}F_i(z)$ for all $\lambda\in\F_{2^k}$
and all $z$, where $1\le d_i<2^k$.
Throughout this paper, we consider only nontrivial scalar
actions, i.e., $|S|>1$ and $k>1$, respectively.

\begin{proposition}\label{prop:projective}
	Let $n=2m$, $m\geq 5$, $q=2^m$, and let $f$ be an
	APN function given in Theorem~\ref{th:construction}.
	Then the following statements hold.
	
	\smallskip
	\noindent\textit{i) If $m$ is odd,} then $f$ is
	CCZ-equivalent neither to a cyclotomic mapping
	nor to a multivariate projective mapping over
	any $\F_{2^k}$ with $k>1$.
	
	\smallskip
	\noindent\textit{ii) If $m$ is even,} then $f$ is
	an $m$-projective mapping over $\F_4$.
	Moreover, $f$ is not CCZ-equivalent to any
	cyclotomic mapping or to any multivariate
	projective mapping over $\F_{2^k}$ with $k>2$.
\end{proposition}
\begin{IEEEproof}
	The proof is inspired by the work of Kaspers and
	Zhou~\cite{KZ} and Baudrin \emph{et al.}~\cite{BCP}.
We first determine the possible forms of the $\F_2$-linear
automorphisms of the graph of $f$ by comparing coefficients.
Put $R(z)=\T(G(z))$ and retain the notation in
Table~\ref{tab:models} and the convention in \eqref{eq:R}.
Since $f$ is a quadratic APN function with $f(0)=0$,
it follows from \cite[Prop.~11]{BCP} that every such
automorphism has the form
	\[
	(z,y)\mapsto(L(z),M(z)+N(y)),
	\]
	where $L,M,N$ are $\F_2$-linear, $L,N$ are bijective and
	\[
	f(L(z))=M(z)+N(f(z)).
	\]
	We claim that, for some $\sigma=2^j$, $0\le j<m$,
	$r,s\in\F_{q^2}$ and $c\in\F_q^*$,
	\[
	L(z)=rz^\sigma+sz^{q\sigma},
	\qquad R(L(z))=cR(z)^\sigma.
	\]
	Since $a,a^q$ form a basis of $\F_{q^2}$ over $\F_q$,
	each coordinate of $M(z)+N(f(z))$ with respect to this
	basis is a linear term plus $A(z^{q+1})+B(R(z))$,
	where $A,B$ are linearized polynomials over $\F_q$
	of degree less than $q$.
For a quadratic term $z^{2^i+2^j}$, where
$0\leq i<j<2m$, we have
\[
j-i\equiv
\begin{cases}
	0\pmod m, & \text{if the term occurs in } A(z^{q+1}),\\
	\pm1\pmod m, & \text{if the term occurs in } B(R(z)).
\end{cases}
\]
Indeed, the first assertion follows from
$2^k(q+1)=2^{k+m}+2^k$.
For the second assertion, note that
$D(z)^3$, $P(z)D(z)$ and $C_h(z)$ are linear
combinations of
\[
z^3,\quad z^{q+2},\quad z^{2q+1},\quad z^{3q}.
\]
The assertion then follows from \eqref{eq:R} and
the fact that raising a quadratic term to a power
of two preserves the difference of its two indices
up to sign modulo $m$.
	Moreover, these three functions are linearly independent over $\F_q$.
	For odd $m$, this follows by comparing the coefficients
	of $z^3$ and $z^{3q}$ and noting that $h\ne h^{-1}$.
	For even $m$, it suffices to evaluate these functions
	at $1$ and $\rho$, noting that
	\[
	P(1)=P(\rho)=0,\qquad D(1)=1,\qquad
	D(\rho)\in\{0,1\},
	\]
	and
	\[
	C_h(1)=h,\qquad C_h(\rho)=h^{-1}.
	\]
	In both cases, $P(z)D(z)$ is not identically zero.
Write $B(t)=\sum_{i=0}^{m-1}b_i t^{2^i}$.
	It follows from \eqref{eq:R} that the terms with
	indices $\{i,i+1\}$ in $B(R(z))$ vanish if and only if
	\[
	b_i=b_{i-1}=b_{i-2}=0,
	\]
	where the subscripts are taken modulo $m$.
Indeed, the sum of the terms with indices
$\{i,i+1\}$ modulo $m$ in $B(R(z))$ is
\[
b_i(\ell D(z)^3)^{2^i}
+b_{i-1}(P(z)D(z))^{2^i}
+b_{i-2}\left(\frac{C_h(z)}{\sqrt{\ell}}\right)^{2^i}.
\]
The assertion follows from the linear independence
of $D(z)^3$, $P(z)D(z)$ and $C_h(z)$ over $\F_q$.
	
	Write
	\[
	L(z)=\sum_{i=0}^{2m-1}r_i z^{2^i},\qquad r_i\in\F_{q^2},
	\]
	and let $v_i=(r_i,r_{i+m}^q)^{\rm T}$, with subscripts
	taken modulo $2m$. We call $i\bmod m$ the index of $v_i$.
For $0\leq i<j<2m$, the coefficient of $z^{2^i+2^j}$
in $L(z)^{q+1}$ is
\[
r_i r_{j+m}^q+r_j r_{i+m}^q
=\det(v_i,v_j).
\]
In particular,
\[
\det(v_i,v_j)=0
\quad\text{if}\quad
j-i\not\equiv 0,\pm1\pmod m.
\]
Suppose that $b_i\ne0$ in the first coordinate.
	Then both pairs $\{i,i+1\}$ and $\{i+2,i+3\}$ occur.
	Thus, there is a nonzero column of index $i$ and
	two columns of indices $i+2$ and $i+3$, respectively,
	which are linearly independent over $\F_{q^2}$.
	Since $m\ge5$, neither
	$i+2$ nor $i+3$ is consecutive to $i$ modulo $m$.
	Hence both columns must be proportional to the first
	one, a contradiction.
	
Consequently, $B=0$ in the first coordinate.
If $A=0$, then
\[
N(\F_{q^2})\subseteq a^q\F_q,
\]
which contradicts the bijectivity of $N$.
Hence $A\ne 0$. It follows that there exists some $0\leq j<m$
such that
\[
\det(v_j,v_{j+m})
=r_j^{q+1}+r_{j+m}^{q+1}\ne0.
\]
	Thus, $v_j$ and $v_{j+m}$ are linearly independent over
	$\F_{q^2}$. Every other column has zero
	determinant with both of them and hence vanishes.
	It follows that
	\[
	L(z)=rz^\sigma+sz^{q\sigma},
	\qquad \sigma=2^j.
	\]
	In view of \eqref{eq:R} and the above expression for $L(z)$,
	the second coordinate $R(L(z))$ contains only quadratic terms
	with index pairs
	\[
	\{j,j+1\},\qquad \{j+1,j+2\},\qquad \{j+2,j+3\}
	\]
	modulo $m$. Thus, both the linear term and $A(z^{q+1})$
	in this coordinate vanish.
	
	As shown above, if $b_i\ne0$, then both pairs
	$\{i,i+1\}$ and $\{i+2,i+3\}$ must occur.
	Since $m\geq5$, this is possible only if $i=j$ modulo $m$.
	Moreover, $b_j\ne0$ by the bijectivity of $N$.
	Consequently,
	\[
	R(L(z))=cR(z)^\sigma,
	\]
	where $c=b_j\in\F_q^*$.
	This proves the claim. Moreover, since
	\[
	L(z)^{q+1}
	=(r^{q+1}+s^{q+1})z^{(q+1)\sigma}
	+\T(rs^qz^{2\sigma}),
	\]
	comparing the linear and quadratic terms gives
	\[
	M(z)=a\T(rs^qz^{2\sigma})
	\]
	and, for every $t\in\F_q$,
	\[
	N(at)=a(r^{q+1}+s^{q+1})t^\sigma,
	\qquad
	N(a^qt)=a^qct^\sigma.
	\]
	Hence $M$ and $N$ are uniquely determined by $L$.
	
	Replacing $z$ by $\lambda z$, $\lambda\in\F_q^*$,
	in $R(L(z))=cR(z)^\sigma$, we obtain three distinct
	exponents $3\sigma,6\sigma,12\sigma$ modulo $q-1$.
	Comparing the first two terms in \eqref{eq:R} gives
	\begin{align*}
		\ell D(L(z))^3
		&=c\ell^\sigma D(z)^{3\sigma},\\
		P(L(z))^2D(L(z))^2
		&=cP(z)^{2\sigma}D(z)^{2\sigma}.
	\end{align*}
	The first equality shows that the two $\F_q$-linear
	forms $D(L(z))$ and $D(z)^\sigma$ in $z^\sigma$
	have the same kernel. Hence there exists some $b\in\F_q^*$ such that
	\[
	D(L(z))=bD(z)^\sigma.
	\]
Taking square roots in the second equality gives
\[
bP(L(z))D(z)^\sigma
=\sqrt{c}P(z)^\sigma D(z)^\sigma.
\]
Using $z^{q^2}=z$, both sides can be expressed
as polynomials in $z^\sigma$ of degree at most
$3q<q^2$. Since $z^\sigma$ runs through $\F_{q^2}$,
the above equality holds as a polynomial identity.
Cancelling $D(z)^\sigma$, we obtain
\[
P(L(z))=eP(z)^\sigma,
\]
where $e=\sqrt{c}/b\in\F_q^*$. We have
\[
c=\ell^{1-\sigma}b^3=b^2e^2.
\]
	
Suppose that $f$ is CCZ-equivalent to a cyclotomic
or a multivariate projective mapping. We may assume
that the CCZ-equivalence is linear.
Indeed, since $f$ is quadratic, the mapping
\[
(z,y)\mapsto(z+d,y+f(z+d)+f(z))
\]
is an affine automorphism of the graph of $f$ for every
$d\in\F_{q^2}$ (see \cite[Eq.~(17)]{Yoshiara}
and \cite[p.~23]{BCP}).
If the given CCZ-equivalence maps $(d,f(d))$ to $(0,0)$,
then precomposing it with the above automorphism gives
an affine permutation sending $(0,0)$ to $(0,0)$,
which is therefore $\F_2$-linear.
Let $\lambda\ne1$ be an element of the corresponding
scalar group. By \cite[Prop.~5]{BCP}, its action on the
graph of the other mapping is linear. Conjugating this
action by the CCZ-equivalence gives an automorphism
of the graph of $f$ sending $(z,f(z))$ to $(L(z),f(L(z)))$.
For $z\ne0$, the image of $(z,f(z))$ under the
CCZ-equivalence has a nonzero first coordinate.
Since the $i$-th power of the scalar action multiplies
this coordinate by $\lambda^i$, we have
\[
L^i(z)=z\quad\Longleftrightarrow\quad \lambda^i=1
\qquad\text{for every }i\ge1.
\]
In particular, $L(z)\ne z$ for all $z\in\F_{q^2}^*$. 
	
\newpage
\textit{i) Let $m$ be odd.}
	
	Since $P(z)=z^{q+1}$, comparing the coefficients
	of $z^{2\sigma}$ in
	$P(L(z))=eP(z)^\sigma$ gives $rs^q=0$.
	As $D(z)=\T(z)$, we obtain
	\[
	L(z)=bz^{2^i},\qquad i=j\ \text{or}\ j+m,
	\]
	and $e=b^2$. It follows from
	$c=\ell^{1-\sigma}b^3=b^2e^2$ that
	\[
	b^3=\ell^{1-2^i}.
	\]
	Since $m$ is odd, we have $\gcd(3,q-1)=1$.
	Hence there exists a unique $t\in\F_q^*$ such that
	$t^3=\ell$. Thus,
	\[
	b=t^{1-2^i},
	\]
	which implies
	\[
	L(t)=bt^{2^i}=t,
	\]
	a contradiction. This proves $i$).
	
	\smallskip
	\noindent\textit{ii) Let $m$ be even.}
	
	We first show that $f$ is an $m$-projective mapping
	over $\F_4$. Since $m$ is even, we have
	$\F_4\subseteq\F_q$. For any $\lambda\in\F_4$,
	we have
	\[
	\lambda^3=\lambda^6=\lambda^{12}.
	\]
	It follows from \eqref{eq:R} that
	\[
	f(\lambda z)=a\lambda^2z^{q+1}
	+a^q\lambda^3R(z).
	\]
	Since $a,a^q$ form a basis of $\F_{q^2}$ over
	$\F_q$ and $[\F_q:\F_4]=m/2$, we conclude that
	$f$ is an $m$-projective mapping over $\F_4$.
	Note that this argument also applies to $m=2$ and $4$.
	
	It remains to show that $f$ is not CCZ-equivalent
	to any cyclotomic mapping or to any multivariate
	projective mapping over $\F_{2^k}$ with $k>2$.
	Suppose, to the contrary, that such a mapping exists.
Let $p$ be any prime divisor of the order of the
corresponding scalar group. Taking $\lambda$ of order $p$
in this group, we obtain
\[
L^p=\mathrm{Id},\qquad L(z)\ne z
\quad\text{for all }z\in\F_{q^2}^*.
\]
	We claim that $\sigma=1$. Recall that
	$L(z)=rz^\sigma+sz^{q\sigma}$. For any $t\in\F_q$
	and $z\in\F_{q^2}$, we have
	\[
	L(tz)=t^\sigma L(z).
	\]
	It follows by induction that
	\[
	L^i(tz)=t^{\sigma^i}L^i(z)
	\]
	for every nonnegative integer $i$.
	Taking $z=1$ and noting that $L^p=\mathrm{Id}$,
	we obtain
	\[
	t=L^p(t)=t^{\sigma^p}L^p(1)=t^{\sigma^p}
	\]
	for all $t\in\F_q$.
If $\sigma\ne1$, then the automorphism $t\mapsto t^\sigma$
of $\F_q$ has order $p$. Thus $0,j,2j,\ldots,(p-1)j$
are pairwise distinct modulo $m$. Using $t^q=t$, we can write
\[
\sum_{i=0}^{p-1}L^i(t)
=\sum_{i=0}^{p-1}L^i(1)t^{\sigma^i}
\]
as a linearized polynomial in $t$ of degree less than $q$.
Its coefficient of $t$ is $L^0(1)=1$. Hence we can choose
$t\in\F_q$ such that the sum is nonzero.
Since $L^p=\mathrm{Id}$, we have
\[
L\left(\sum_{i=0}^{p-1}L^i(t)\right)
=\sum_{i=1}^{p}L^i(t)
=\sum_{i=0}^{p-1}L^i(t),
\]
contrary to $L(z)\ne z$ for all $z\in\F_{q^2}^*$.
Hence $\sigma=1$.

	By \eqref{eq:P}, we have
	\[
	P(z)=\T(z)\T(\rho^qz).
	\]
	Since $P(L(z))=eP(z)$, $L$ permutes the two lines
	$\F_q$ and $\rho\F_q$ on which $P$ vanishes.
	As $p$ is odd, $L$ preserves each of them.
	Noting that $D(L(z))=bD(z)$ and $D(1)=1$,
	we obtain
	\[
	L(1)=b,\qquad L(\rho)=v\rho
	\]
	for some $v\in\F_q^*$.
	Evaluating $P(L(z))=eP(z)$ at $z=1+\rho$ gives
	$e=bv$. Moreover, comparing the last terms in
	\eqref{eq:R} at $z=1$ and noting that $C_h(1)=h\ne0$,
	we obtain
	\[
	b^{12}=c=b^3=b^4v^2.
	\]
	Since $L^p=\mathrm{Id}$ and $L(1)=b$, we have
	$b^p=1$. Moreover, $b=L(1)\ne1$. Thus $b$ has order $p$.
It follows from $b^9=1$
	that $p=3$. Hence $v=b$ and
	\[
	L(z)=bz.
	\]
Since $b^3=1$, we have $c=1$. It follows that
$M=0$ and
\[
N(at)=ab^2t,\qquad N(a^qt)=a^qt
\]
for all $t\in\F_q$.
Since $b\ne1$ and $b^2\ne1$, we have
\[
(bz,N(y))=(z,y)
\quad\Longleftrightarrow\quad
z=0\ \text{and}\ y\in a^q\F_q.
\]
Thus the equation $(bz,N(y))=(z,y)$ has exactly $q$
solutions in $\F_{q^2}\times\F_{q^2}$.

In the cyclotomic case, the corresponding equation
before conjugation is
\[
(\lambda z,\lambda^d y)=(z,y).
\]
Since $\lambda\ne1$, this equation has only the solution
$(0,0)$ if $\lambda^d\ne1$ and exactly $q^2$ solutions
if $\lambda^d=1$. This is impossible since conjugation
gives a bijection between the two solution sets.
	
	For a multivariate projective mapping over $\F_{2^k}$,
	every prime divisor of $2^k-1$ must be $3$.
	Hence $k$ is even. Since
	\[
	2^k-1=(2^{k/2}-1)(2^{k/2}+1)
	\]
	and
	\[
	\gcd(2^{k/2}-1,2^{k/2}+1)=1,
	\]
	we necessarily have $2^{k/2}-1=1$, i.e., $k=2$,
	which contradicts $k>2$.
	This completes the proof.
\end{IEEEproof}

By Proposition~\ref{prop:projective} and \cite[Th.~1]{BCP},
for $m\ge5$ our APN functions are CCZ-inequivalent to those in
\cite[Table~1]{BCP} in the same dimension. Indeed, a $2$-, $3$-
or $4$-projective mapping in dimension $2m\ge10$ requires a field
with more than four elements.

\begin{corollary}\label{cor:automorphisms}
Let $m\geq 5$ be odd, $q=2^m$, and let $f_{\ell,u}$ be the
function in part~$i$) of Theorem~\ref{th:construction}.
If $u$ generates $U_{q+1}$, then the identity
is the only $\F_2$-linear automorphism of the
graph of $f_{\ell,u}$.
Moreover, the full automorphism group of the graph has order
$2^{2m}$, the smallest possible for a quadratic function over $\F_{q^2}$.
\end{corollary}
\begin{IEEEproof}
Since $u$ has order $q+1$, $f=f_{\ell,u}$ is APN by
Theorem~\ref{th:construction}. Let $(z,y)\mapsto(L(z),M(z)+N(y))$
be any $\F_2$-linear automorphism of the graph of $f$.
By the proof of Proposition~\ref{prop:projective}, we have
\[
L(z)=bz^{2^i},\qquad b^3=\ell^{1-2^i},\qquad
R(bz^{2^i})=b^6R(z)^{2^i}
\]
for some $b\in\F_q^*$ and $0\leq i<2m$.
Substituting \eqref{eq:oddall} into the last equality and using
$\ell b^3=b^6\ell^{2^i}$ and $b^{12}/\ell^2=b^6/\ell^{2^{i+1}}$,
we obtain
\[
\T\big((u+u^{2^i})z^{12}\big)=0
\qquad\text{for all }z\in\F_{q^2}.
\]
As $12q<q^2$, the coefficient of $z^{12}$ must vanish. Thus $u^{2^i}=u$.
If $i\ne0$, then $u$ belongs to a proper subfield of $\F_{q^2}$,
which has at most $q$ elements, contradicting the order of $u$.
Hence $i=0$ and $b^3=1$, which implies that $b=1$ since $\gcd(3,q-1)=1$.
Thus $L(z)=z$. Substituting $r=1$, $s=0$,
$\sigma=1$ and $c=1$ into the expressions for
$M$ and $N$ in the proof of
Proposition~\ref{prop:projective}, we obtain
\[
M(z)=0,\qquad N(at)=at,\qquad N(a^qt)=a^qt
\]
for all $t\in\F_q$.
Since $a,a^q$ form a basis of $\F_{q^2}$ over
$\F_q$, we have $N=\mathrm{Id}$.
This proves the first assertion.

For any quadratic function $F$ over $\F_{q^2}$ and any $d\in\F_{q^2}$,
the mapping
\[
(z,y)\mapsto(z+d,y+F(z+d)+F(z))
\]
is an affine automorphism of the graph of $F$ sending
$(0,F(0))$ to $(d,F(d))$. This gives $2^{2m}$ distinct automorphisms.
Now let $\mathcal A$ and $\mathcal B$ be affine automorphisms of
the graph of $f$ with $\mathcal A(0,0)=\mathcal B(0,0)$.
Then $\mathcal A^{-1}\circ\mathcal B$ is $\F_2$-linear and hence
the identity. Thus $\mathcal A=\mathcal B$, so there is exactly one
automorphism for each of the $2^{2m}$ possible images of $(0,0)$.
\end{IEEEproof}

\section{Comparison With Known Results}\label{sec:ten}

In this section, we compare the APN functions obtained from
Theorem~\ref{th:construction} with those from known infinite
families. We consider three functions for $n=10$ and two for $n=12$.

\begin{example}\label{ex:ten}
Let $n=10$ and let $\alpha$ be a root of the primitive polynomial
$X^{10}+X^6+X^5+X^3+X^2+X+1$ as in \cite[Example~1]{Zheng}.
Taking $a=\alpha$, $\rho=\alpha^{341}$, $\ell=1$ and
$u=\alpha^{31j}$ in \eqref{eq:traceform} and \eqref{eq:oddall},
we obtain
\begin{equation}\label{eq:example}
 f_j(z):=f_{1,\alpha^{31j}}(z)=\alpha z^{33}+\alpha^{32}\Tr_5^{10}
  \big(z^3+z^{34}+z^{68}+\alpha^{31j}z^{12}\big),
 \qquad j=1,5,11.
\end{equation}
Note that $\Tr_5^{10}(\rho)=1$. For $j=1,5,11$, we have
$u^{33}=1$ and $u^{11}=\alpha^{341j}\ne1$. Thus $f_1$, $f_5$
and $f_{11}$ are APN by part~i) of Theorem~\ref{th:construction}.
\end{example}

\begin{example}\label{ex:twelve}
Let $n=12$ and let $\alpha$ be a root of the primitive polynomial
$X^{12}+X^6+X^4+X+1$. Take $a=\alpha$, $\rho=\alpha^{1672}$
and $u=\alpha^{65}$. For the first family, take $\ell=1$.
Then $\Tr_6^{12}(\rho)=1$ and $u$ is a primitive element of
$\F_{64}$. For simplicity, we write
\[
F^{(1)}:=f_{1,\alpha^{65}},\quad F^{(2)}:=g_{\alpha^{65}},\qquad
F^{(i)}(z)=\alpha z^{65}+\alpha^{64}\Tr_6^{12}\big(G_i(z)\big),\quad i=1,2,
\]
where
\begin{align*}
 G_1(z)&=\alpha^{921}z^3+\alpha^{3882}z^{66}
   +\alpha^{325}z^6+\alpha^{390}z^{132}
   +\alpha^{176}z^{12}+\alpha^{3619}z^{264},\\
 G_2(z)&=\alpha^{1614}z^3+\alpha^{2748}z^{66}
   +\alpha^{2152}(z^6+z^{132})
   +\alpha^{176}z^{12}+\alpha^{3619}z^{264}.
\end{align*}
Since $u^{21}\ne1$, both functions are APN by
Theorem~\ref{th:construction}.
\end{example}

We
compare the differential spectra and the extended Walsh spectra
of the corresponding ortho-derivatives. Let $D_i(F)$ denote the multiplicity of $i$
in the differential spectrum of $\Pi_F$. In particular,
\[
 D_{14}(F)=\#\{(a,b)\in\F_{2^n}^*\times\F_{2^n}:
                      \delta_{\Pi_F}(a,b)=14\}.
\]
In Table~\ref{tab:five}, $W_0$ and $W_{\max}$ denote the
multiplicity of zero and the largest value in the extended
Walsh spectrum of $\Pi_F$, respectively.

\begin{table}[!htb]
\centering
\caption{Spectral Data for the Ortho-Derivatives in
Examples~\ref{ex:ten} and~\ref{ex:twelve}}
\label{tab:five}
\small
\renewcommand{\arraystretch}{1.12}
\setlength{\tabcolsep}{5.5pt}
\begin{tabular}{clrrrrrrrrrr}
\toprule
$n$ & $F$ & $D_0$ & $D_2$ & $D_4$ & $D_6$ & $D_8$ & $D_{10}$ &
 $D_{12}$ & $D_{14}$ & $W_0$ & $W_{\max}$\\
\midrule
10 & $f_1$ & 634143 & 319929 & 78610 & 13038 & 1663 & 155 & 12 & 2 & 104189 & 176\\
   & $f_5$ & 634409 & 319337 & 78983 & 13013 & 1637 & 154 & 17 & 2 & 104370 & 160\\
   & $f_{11}$ & 634720 & 318706 & 79315 & 13035 & 1575 & 176 & 20 & 5 & 104395 & 152\\
\midrule
12 & $F^{(1)}$ & 10169340 & 5094738 & 1267692 & 212199 & 26217 & 2667 & 231 & 36 & 836139 & 328\\
   & $F^{(2)}$ & 10167021 & 5098635 & 1267083 & 210753 & 26883 & 2511 & 225 & 9 & 832878 & 368\\
\bottomrule
\end{tabular}
\end{table}

It follows from the values of $D_0$ in Table~\ref{tab:five}
that $f_1$, $f_5$ and $f_{11}$ are pairwise CCZ-inequivalent.
Similarly, $F^{(1)}$ and $F^{(2)}$ are CCZ-inequivalent.

The values of $D_{14}$ in Table~\ref{tab:five} also verify
part~i) of Proposition~\ref{prop:projective} for the three
functions in Example~\ref{ex:ten}.
Indeed, by the proof of Proposition~\ref{prop:projective},
either scalar action would induce a free action on
$\F_{2^{10}}^*$.
Since $B_f(L(d),L(z))=N(B_f(d,z))$, it follows from \eqref{eq:pi} that
\[
\Pi_f(L(d))=(N^*)^{-1}(\Pi_f(d)),
\]
where $N^*$ is the adjoint of $N$ under the trace pairing.
Thus, the rows of the difference distribution table of
$\Pi_f$ in the same orbit differ only by a permutation
of the columns. Hence the order of the scalar group divides
both $1023$ and $D_{14}(f)$, a contradiction since
$\gcd(1023,D_{14}(f))=1$.

\begin{table}[!htb]
\centering
\caption{Comparison of the Multiplicities of 14 in the Differential
Spectra of the Ortho-Derivatives}
\label{tab:known}
\small
\renewcommand{\arraystretch}{0.98}
\setlength{\tabcolsep}{4.5pt}
\begin{tabular}{@{}clll@{}}
\toprule
$n$ & Source & Quadratic APN functions & Values of $D_{14}$\\
\midrule
10 & Known infinite families & Gold, F3, F4 and the Carlet family~\cite{Carlet} & $0$\\
   & & F11~\cite{BHK}, F12~\cite[Th.~2]{Zheng}, F14--F16~\cite{HIK,SQL} & $0$\\
   & & F18 (Taniguchi~\cite{Taniguchi}) & $0,31$\\
   & & F20, F21 (G\"olo\u{g}lu~\cite{Gologlu}) & $0$\\
   & & F22~\cite{LZLQ} (F19 in \cite[Table~III]{HIK}) & $0$\\
   & & F24, F25~\cite{CLV} (F21, F22 in \cite[Table~III]{HIK}) & $0$\\
   & & Calderini~\cite[Ths.~A, D and E]{Cal} & $0$\\
\cmidrule(l){2-4}
   & Further comparisons & The 20 functions in \cite[Table~III]{Zheng} & $0,31$\\
   & & The six functions in \cite[Table~2]{BIK} & $0$\\
   & & APN functions in \cite[Remark~3, eq.~(25)]{Zheng} & $0,31$\\
   & & $G_1,G_2,F_l,F_1,F_2,F_3$ in \cite[Table~IV]{HIK} & $0$\\
   & & $G_s,G'_s$ in \cite[Sec.~4.5]{IK} and the functions in \cite[Th.~1]{SPZ} & $0$\\
\cmidrule(l){2-4}
   & Theorem~\ref{th:construction}\,(i) & $f_1$ in Example~\ref{ex:ten} & $\mathbf{2}$\\
   & & $f_5$ in Example~\ref{ex:ten} & $\mathbf{2}$\\
   & & $f_{11}$ in Example~\ref{ex:ten} & $\mathbf{5}$\\
\midrule
12 & Known infinite families & Gold, F3, F17, F24, F25 and the trivariate functions in \cite{LK,GK} & $0$\\
   & & F1--F2 & $0,630,945$\\
   & & F4 & $27,156$\\
   & & F5 & $72,144$\\
   & & F6 & $90,120$\\
   & & F7--F9~\cite{BBMM,BBMM11} and F13~\cite{LZLQ} & $0,7,14,21,28$\\
   & & F18 (Taniguchi~\cite{Taniguchi}) & $0,126$\\
   & & F19 & $252$\\
   & & F23 (G\"olo\u{g}lu and K\"olsch~\cite{GKBip}) & $1134$\\
   & & Functions in \cite[Th.~D]{Cal} & $63$\\
\cmidrule(l){2-4}
   & Theorem~\ref{th:construction}\,(i) & $F^{(1)}$ in Example~\ref{ex:twelve} & $\mathbf{36}$\\
   & Theorem~\ref{th:construction}\,(ii) & $F^{(2)}$ in Example~\ref{ex:twelve} & $\mathbf{9}$\\
\bottomrule
\addlinespace[0.3ex]
\multicolumn{4}{@{}l@{}}{\footnotesize
We do not list Bellini's four new examples for $n=10$ separately,
since no infinite family was given for them in~\cite{Bellini}.}\\
\end{tabular}
\end{table}

Table~\ref{tab:known} lists the distinct values of
$D_{14}$ obtained for all admissible parameters
of the indicated constructions in the corresponding
dimensions. Whenever different parameter choices
were known to yield EA-equivalent functions, it
sufficed to consider one representative.
The same CCZ-class may occur in more than one row.
We follow the numbering F1--F25 in
\cite[Tables~2 and~3]{IK}.
\begin{theorem}\label{th:new}
No function in Examples~\ref{ex:ten} and~\ref{ex:twelve}
is CCZ-equivalent to an APN power function or to an APN function
obtained from any of the previous constructions listed in
Table~\ref{tab:known} for the same dimension.
\end{theorem}
\begin{IEEEproof}
By \cite[Th.~2]{YoshiaraPower}, we need only consider Gold
functions among the APN power functions.
For the APN functions obtained from the previous constructions
listed in Table~\ref{tab:known}, we have $D_{14}\in\{0,31\}$
for $n=10$ and $D_{14}\notin\{9,36\}$ for $n=12$.
The assertion follows from Table~\ref{tab:five}.
\end{IEEEproof}

\begin{remark}
For $n=10$, let $B(x)=x^3+\alpha^{341}x^{36}$ as in
\cite[Table~III]{Zheng}. Taking $\beta=\alpha^{341}$ in
\cite[Table~2]{BIK}, we see that the second function is
$B(x)+B(x)^{32}+B(x)^{256}$. The linear mapping
$x\mapsto x+x^{32}+x^{256}$ is a permutation of $\F_{2^{10}}$.
Indeed, if $x+x^{32}+x^{256}=0$, then $x^{256}\in\F_{32}$,
whence $x\in\F_{32}$ and $x=0$.

The 20 functions in \cite[Table~III]{Zheng}, the other five in
\cite[Table~2]{BIK} and Bellini's $\mathrm{N1}$--$\mathrm{N4}$
in \cite[Appendix~A]{Bellini} have ortho-derivatives with pairwise
distinct differential spectra. They represent the 29 classes
in~\cite{Data}. The 44, 11 and 22 parameter choices in
\cite[Ths.~A, D and E]{Cal} yield two, one and two of these
classes, respectively.

Of the 29 functions, 26 have $D_{14}=0$, two have $D_{14}=5$
and one has $D_{14}=31$. We verified an EA-equivalence between
$f_{11}$ and $\mathrm{N4}$ on all $2^{10}$ inputs. Thus, adjoining
$f_1$ and $f_5$ gives 31 pairwise CCZ-inequivalent quadratic APN
functions over $\F_{2^{10}}$.
\end{remark}

\section{Conclusion}

In this paper, we have constructed two new infinite families
of quadratic APN functions over $\F_{q^2}$ by using the
relative trace framework, where $q=2^m$.
The first family exists for both odd and even $m$, and the
second for even $m$. By taking $H(z)=\rho z^{q+1}$ with
$\rho+\rho^q=1$, we have obtained a necessary and sufficient
condition on the parameter $u$ for the resulting functions
to be APN. Of particular interest is the first family for odd
$m\ge5$. None of the APN functions in this family
is CCZ-equivalent to a cyclotomic mapping or to a
multivariate projective mapping over any $\F_{2^k}$
with $k>1$. This gives an infinite family of the
type sought by Baudrin, Canteaut and
Perrin~\cite[p.~12]{BCP}. For even $m$, both families are $m$-projective
over $\F_4$. Thus, the size of the underlying
subfield is fixed while the number of coordinates
can be arbitrarily large, as suggested in
\cite[p.~28]{BCP}. Moreover, for even $m\ge6$,
no APN function in either family is CCZ-equivalent
to a cyclotomic mapping or to a multivariate
projective mapping over any $\F_{2^k}$ with $k>2$.

By comparing the spectra of the corresponding
ortho-derivatives, we have obtained three pairwise
CCZ-inequivalent APN functions in dimension ten and two
in dimension twelve. In dimension ten, two of the three
functions are CCZ-inequivalent to all 29 previously known
quadratic APN functions considered in Section~\ref{sec:ten}.
The third is CCZ-equivalent to a previously known sporadic
example. Thus our first family provides an infinite
construction for this example up to CCZ-equivalence.
In dimension twelve, the two functions are obtained from
the two families, respectively.
All five functions are CCZ-inequivalent to those obtained
from the known infinite families listed in
Table~\ref{tab:known} in the corresponding dimensions.

\end{document}